\documentclass[12pt, a4paper]{article}
\usepackage[font=footnotesize]{caption}
\usepackage[utf8]{inputenc}
\usepackage{graphicx}
\usepackage{authblk}
\usepackage{booktabs}
\usepackage{verbatim}
\usepackage{url}
\usepackage{caption}
\usepackage{subcaption}
\usepackage{indentfirst}
\usepackage{url}
\usepackage{amssymb}
\usepackage{amsmath}

\usepackage{multirow}
\usepackage[table,xcdraw]{xcolor}

\usepackage{todonotes}

\usepackage{rotating}
\usepackage{array}
\title{Modularity, Hierarchy, and Complexity \\ of Dendrograms}
\author{Alexandre Benatti$^1$ and \\ Luciano da F. Costa$^2$}

\affil{
$^1$Institute of Mathematics and Statistics - DCC \\
University of S\~ao Paulo \\
Rua do Mat\~ao, 1010, \\ S\~ao Paulo, SP 05508-090 Brazil %\\ \vspace{0.5cm}
\\ \vspace{0.5cm}
$^2$S\~ao Carlos Institute of Physics - DFCM \\
University of S\~ao Paulo \\
Av. Trabalhador S\~ao-Carlense, 400, \\ S\~ao Carlos, SP 13566-590 Brazil \\
(Prof. Senior)
}

\date{\emph{12th Nov., 2026}}

\begin{document}

\maketitle

\begin{abstract}
Modularity and hierarchy are properties underlying many theoretical and real-world structures and dynamics. Complexity corresponds to another important property of those entities. In the present work, a possible approach to quantify the complexity of dendrograms is developed. First, recently described methods are adopted in order to quantify the modularity and hierarchy of dendrograms. Then, the concept of poles of simplicity is adopted as a reference for quantification of complexity. Three poles are defined respectively to the structures presenting maximum modularity and maximum hierarchy, as well as the simplest structure corresponding to the dendrogram obtained from the perfectly regular toroidal hypercube of infinitesimally spaced points. Then, the complexity of a given dendrogram can be quantified in terms of the minimal distance between the point defined by the overall modularity and hierarchy of the given structure and the three adopted poles of simplicity. The distribution of complexity in the modularity-hierarchy space is characterized by three regions of relatively high complexity, which are used to classify the type of complexity of the analyzed dendrograms. The potential of the approach is illustrated using several types of dendrograms. Because complex networks can be transformed into respective dendrograms, the described concepts and methods can be considered for the characterization of the complexity also of those structures.
\end{abstract}

\section{Introduction}\label{sec:Introduction}

Despite continuing efforts to approach complexity (e.g.~\cite{wiener1948,mccabe1976,gell2002,prigogine2018order,newman2011}) qualitatively and quantitatively, a definitive understanding of this key concept remains elusive. This situation is reflected in the number of different ways in which this concept has been addressed, which include Shannon entropy, mutual information, Kolmogorov, descriptive, chaos, fractals, and Lyapunov coefficient, among other possibilities. One particularly interesting approach to complexity consists in considering a conceptual counterpart, namely \emph{simplicity}. 

Complex networks (e.g.~\cite{albert2002,newman2003structure,boccaletti2006,newman2018networks}) are of particular interest because they can be used, especially when incorporating additional information into nodes and edges, to represent and model virtually every possible discrete system. Complex networks have been typically understood as graphs which are noticeably distinct from regular (or statistically regular) graphs (e.g.~\cite{costa2018what,costa2007characterization, da2009seeking}), especially the Erd\H{o}s--R\'enyi (ER) type of network (e.g.~\cite{erdos1959random}), which are typically taken as a reference of simplicity since all nodes in these networks tend to have node degree similar to the respective average.

Once the structure of interest is mapped into a set of descriptive measurements or features, it is possible to implement the criterion mentioned above in terms of the distance (or dissimilarity) between the features of the given structure and those of a reference of simplicity, such as a uniformly random counterpart. This distance-based approach is related to the fact that humans tend to consider structures similar to those already known as simple, while those departing significantly from every known possible model would be typically understood as being complex.

Another potentially interesting approach to characterizing the complexity of an entity is in terms of the minimum length of respective description, an approach which is often called as \emph{minimum description approach} to complexity (e.g.~\cite{rissanen1978}). Regular graphs are characterized by all nodes having the same degree. In this sense, from the perspective of minimum description length, this type of structure would be a natural candidate for being simple. However, there are several ways in which a regular graph can depart from simplicity and present complex topology (e.g.~\cite{costa2018what}). That is because the node degree is not enough to completely specify the topology of a generic network.

Toroidal regular graphs, in turn, can be understood as being substantially simpler than a generic regular graph, as it presents perfect topological symmetry implying all topological measurements associated to nodes to be identical. In this sense, the toroidal regular graph is henceforth taken as the absolute reference for simple interconnected structures.

Statistically regular networks, including the Erd\H{o}s--R\'enyi (ER) model, are characterized by most nodes presenting degree similar to the average node degree obtained while considering the whole network. In this sense, this type of graph can be understood as being statistically regular. However, because of statistical fluctuations, uniformly regular networks can present some limited level of intrinsic complexity.

The above considerations suggest the following approach, henceforth developed in the present work, for quantifying the complexity of a given dendrogram with $N$ nodes and average degree $\left< k\right>$: (i) obtain a comprehensive set of measurements of the topology of the network, therefore defining a measurement space; (ii) the complexity $C$ of a given graph can then be quantified in terms of the distance of the respectively point defined in the measurement space defined and a suitable set of points corresponding to the reference for simplicity in that same space. As such, the described approach adopts the distance-based approach outlined above, with the three poles of simplicity being chosen in terms of the minimum description approach, therefore combining those two approaches.

Attention is here focused on dendrograms. However, because graphs and complex networks can be transformed into respective dendrograms (e.g.~\cite{benatti2026net}), the presented developments can also be considered for graphs and networks.

Two main ways in which complex networks (and dendrograms) depart from regular graphs can be characterized by the measurements of \emph{modularity} and \emph{hierarchy}. These are properties not to be observed in statistically regular graphs (except for statistical fluctuations), because this type of graph is characterized by uniform probability of node interconnection. Therefore, in principle, graphs presenting hierarchy and/or modularity would be natural candidates for being understood as complex. However, following the developments described in the present work, those structures would actually turn out to be mostly simple, being actually taken as the poles of simplicity from which to gauge the complexity of other dendrograms in terms of distances or dissimilarities when represented in a feature space. 

One of the key points of the henceforth described approach is that the simplicity of dendrograms cannot be effectively specified while considering only degree regularity. Indeed, simplicity (and therefore complexity) involve more than a single structural property for their characterization. As developed here, these two properties would be \emph{modularity} and \emph{hierarchy}. Interestingly, the completely regular graph (toroid) typically used as a simplicity reference has minimal modularity and hierarchy, being taken as the third pole of simplicity.

The current work addresses the interrelationship between modularity, hierarchy and complexity from the perspective of recently described approaches to quantifying several types of modularity~\cite{benatti2026} and hierarchy~\cite{benatti2026hier} in graphs and complex networks.

The possibility to characterize the structure of dendrograms in terms of modularity and hierarchy is of particular interest also because preliminary experiments~\cite{benatti2026hier} indicated that these two properties, at least as considered in the present work, are largely non-correlated each other. Therefore, complementary information is provided when both these measurements are combined for the characterization of dendrograms.

The developed methodology consists of defining absolute simplicity references for both the modularity and hierarchy, henceforth understood as \emph{poles of simplicity}, and then quantifying the complexity of a given dendrogram as corresponding to the minimal distance, in a measurement space, from respectively defined poles of simplicity.

\begin{figure}[ht]
  \centering
     \includegraphics[width=0.7 \textwidth]{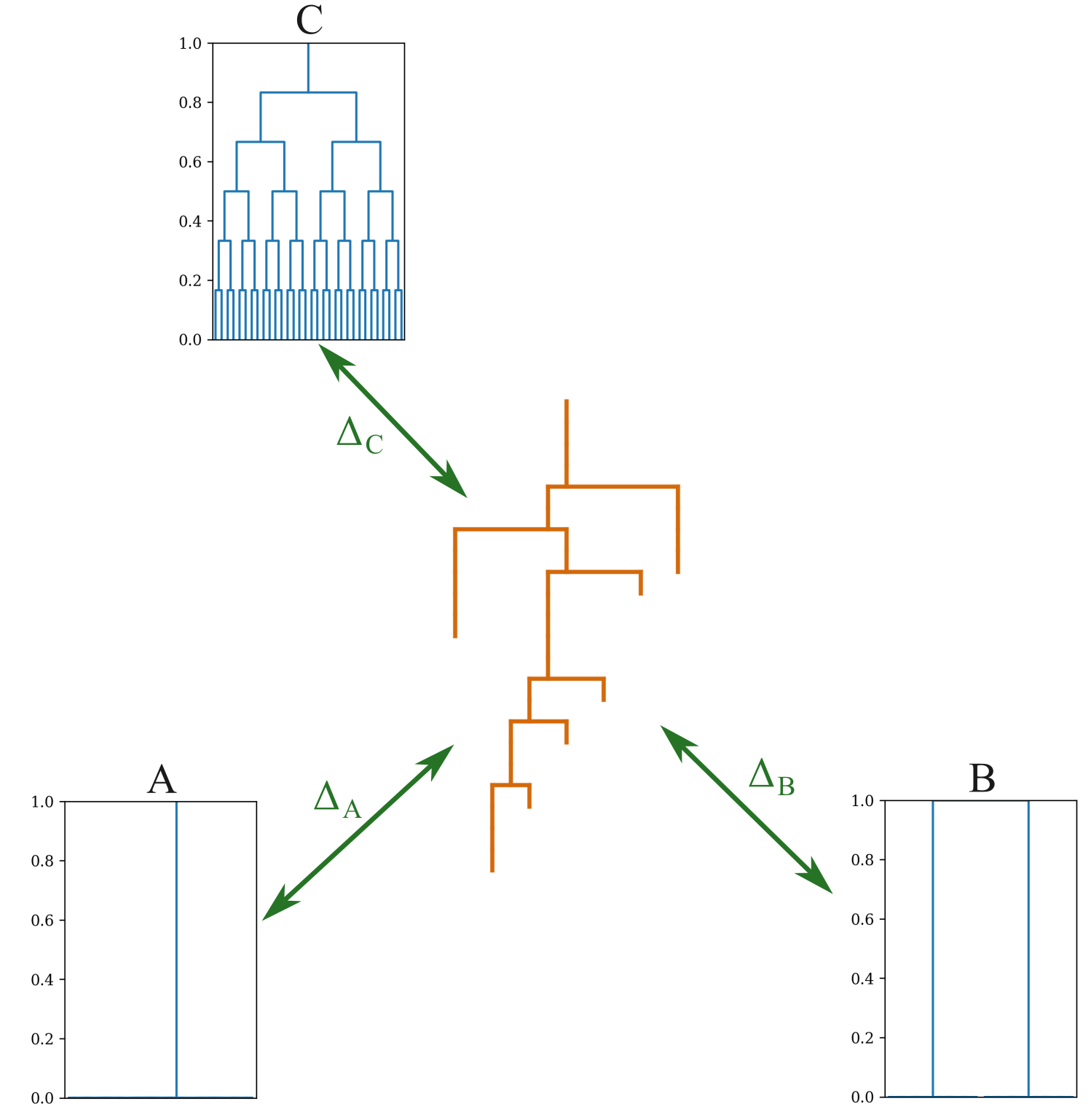}
  \caption{Illustration of the main principle underlying the approach to quantifying complexity of dendrograms developed in the present work. The most distant (in terms of modularity and hierarchy) a given dendrogram (in orange) is from the three reference poles of simplicity A, B, and C, more complex it tends to be.}
  \label{fig:graphical_abstract}
\end{figure}

Figure~\ref{fig:graphical_abstract} illustrates the main basic principle developed in the present work. Given a generic dendrogram (shown in orange), its distance from the three adopted poles of simplicity A, B, and C is obtained considering their respective values of modularity and hierarchy. It is henceforth assumed that all the four structures mentioned above have the same number of hierarchical levels. The closer the given dendrogram is to any of the poles, they are more likely to be approximated by those intrinsically simple structures. Dendrograms that are particularly distant to all poles tend to have larger overall complexity.

This work starts by presenting the main basic concepts, and then the developed methodology. Results are then described and discussed with respect to synthetically generated dendrograms as well as ultrametric dendrograms~\cite{sattath1977,corter1996} obtained from prime partition networks, a type of fractal network, as well as additive dendrograms~\cite{sattath1977,corter1996} associated to DLA and Collatz networks.

\section{Basic Concepts}\label{sec:BasicConcepts}

A \emph{graph} (e.g.~\cite{west2001}) is a structure composed of $N$ nodes and $E$ edges, the latter providing interconnections between the former. Undirected graphs are henceforth assumed. The \emph{degree} of a node is equal to the number of edges connected to it. In a \emph{regular} graph, all nodes have the same degree. As there are several different regular graphs with the same number of nodes and degree, the node degree is insufficient to completely characterize a graph. Henceforth, a graph is said to be \emph{perfectly regular} if and only if it is perfectly symmetric, so that every possible topological measurement associated to the nodes are identical. The toroidal hypercube is an example of perfectly regular graph. A graph with topology markedly different from that of a perfectly regular graph is called a \emph{complex network}.

\emph{Dendrograms} (e.g.~\cite{sokal1958}) are here considered as particular cases of undirected graphs in which paths exist between any pair of nodes while being completely devoid of cycles and loops. Dendrograms have a single root with degree one and at least one leaf, also with degree one. \emph{Inner nodes} in a dendrogram are those that have degree larger or equal to 2, which correspond to the branches of a dendrogram. The vertical axis of a dendrogram is associated to a scale variable $s$ which can be a distance or a dissimilarity. The weight of each edge can be understood as corresponding to a distance or dissimilarity, so that dendrograms can be understood as weighted graphs. The values of $s$ where branches take place are henceforth called \emph{merging points}. A dendrogram can be characterized by its number of leaves $N$ and hierarchical levels $L$, where $L$ denotes the maximum number of merging points between any leaf and the root. For ultrametric dendrograms, these parameters are bounded as $L+1 \leq N \leq 2^L$.

The general range of the scale variable $s$ is the interval $[a,b]$, where $a$ and $b$ are non-negative real values. Typically, the range of a specific dendrogram can be normalized into the interval $[0,1]$, which is adopted henceforth in the case of ultrametric dendrograms.

It is often of interest to consider dendrograms generated synthetically, since this approach allows complete control on the properties of the generated structures as well as a virtually unlimited number of possible structures to be obtained. In the present work, the following method for generating dendrograms with $N$ leaves is employed. 

The method starts by building the topology of the dendrogram. A set of $N$ leaves is considered, all at level $s=0$, and at each step a pair of nodes is merged into a new node, until reaching the root (all nodes merged). Next, the values of the $N-1$ merging levels are defined. Starting from $S_0 = 1$, each subsequent merging value is drawn uniformly from the interval $[0,S_{k-1}]$. The drawn values are then sorted in increasing order and assigned successively to the merges, following the reverse order in which they were created. The resulting dendrogram includes, for each merge, the pair of merged nodes, its merging value, and its level in the original structure.

The present work adopts \emph{modularity} concepts and methods related to dendrogram analysis as described in~\cite{benatti2026}. More specifically, that approach is based on the concept of \emph{infinitesimal modularity}, which is a function $u(s)$ of the scale variable $s$. For each value of $s$, which defines respective groups in the dendrogram, the associated infinitesimal modularity is calculated as a product of two indices, one of them quantifying the balance of number of nodes in each group while the other index quantifies how much the number of groups is similar to the maximum modularity (two equally balanced branches). Several types of modularity associated to each group, merging levels, and the overall modularity can then be obtained by integration of the infinitesimal modularity. In the case of additive dendrograms, the modularity can be normalized in the interval $[0,1]$ by dividing the obtained overall modularity by the length of the range of the scale variable $s$ (horizontal axis).

Regarding the \emph{hierarchy} of dendrograms, we henceforth adopt the approach described in~\cite{benatti2026hier}. Given a dendrogram, the shortest paths from each of the leaves to the root are identified. The merging levels are obtained for each of these paths, and the local hierarchy of each level is quantified in terms of the exponential entropy of the intervals between the merging levels. The overall hierarchy of the dendrogram is then quantified in terms of the average of all the local hierarchy values obtained for all the leaves.

\section{Methodology}\label{sec:Methodology}

\begin{figure}[ht]
  \centering
     \includegraphics[width=0.85 \textwidth]{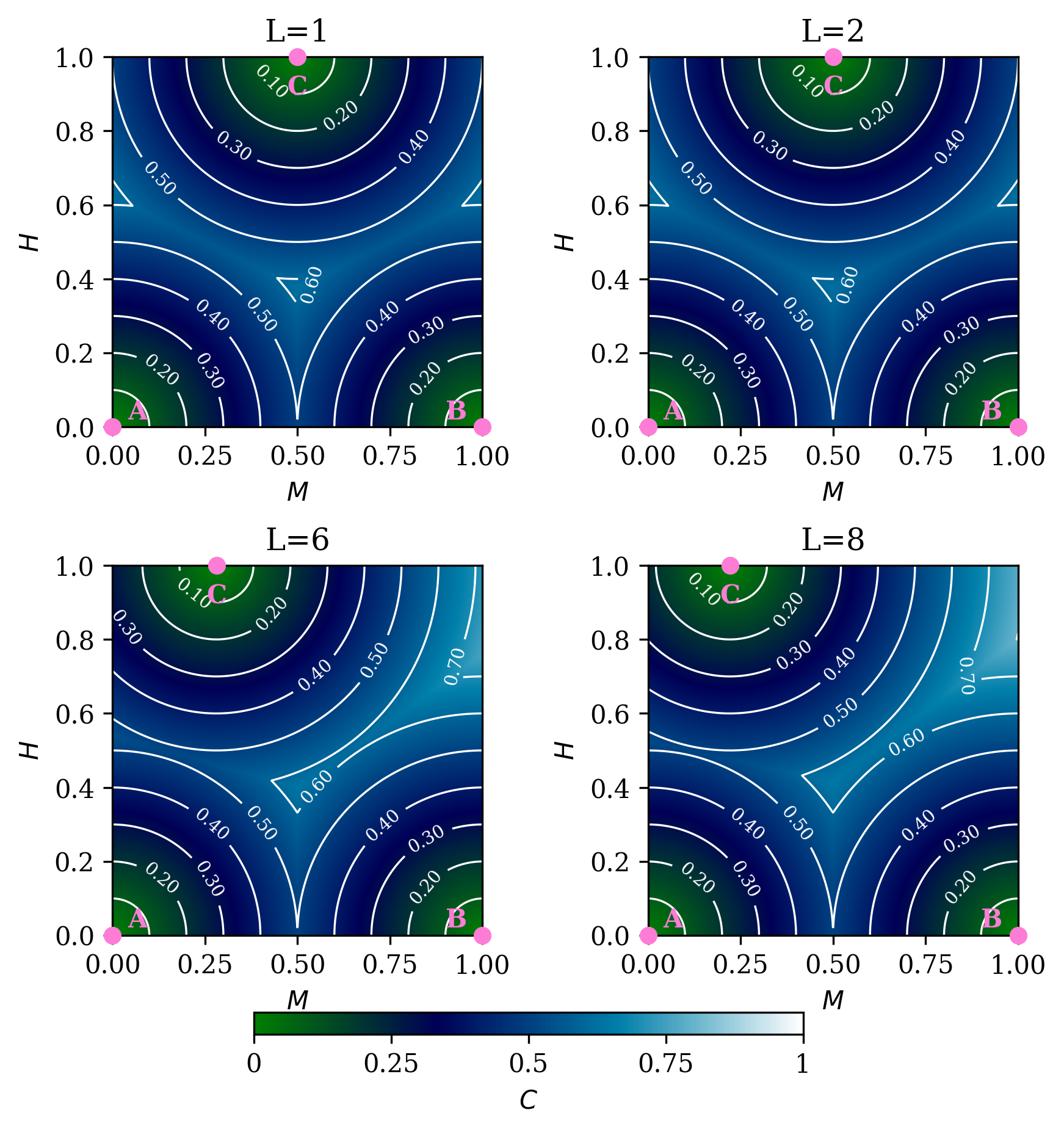}
  \caption{Heatmap representation of the of the landscape of overall complexity $C$, shown jointly with respective level-sets, defined on the $M \times H$ measurement space for $L$ =1, 2, 6, and 8.}
  \label{fig:levelsets}
\end{figure}

As discussed in Section~\ref{sec:Introduction}, the approach to quantifying complexity developed in this work takes into account two properties of dendrograms, namely modularity and hierarchy. These two properties define a respective two-dimensional measurement space $(M, H)$ illustrated in Figure~\ref{fig:levelsets}, which is adopted henceforth.

The first step in the described approach to quantifying complexity consists of specifying the poles of simplicity to be used as reference. The first pole of simplicity corresponds to the dendrogram obtained from the perfectly regular toroidal hypercube, having all points infinitesimally spaced. The infinitesimal distance is required because dendrograms are weighted graphs. Because of its intrinsic symmetry, all smallest distances are identical, so that the dendrogram has no width, consisting of a set of points along the horizontal axis. Since all merging points are identical, their projection on the $s-$axis all share the same value, therefore having overall modularity and hierarchy both equal to zero. This first pole of simplicity A, corresponding to the coordinates $(0,0)$, is illustrated in Figure~\ref{fig:levelsets}. The other two poles of simplicity, indicated as B and C, correspond to the dendrograms presenting either overall modularity or overall hierarchy equal to the maximum value of 1.

In the case of modularity, the respective pole is associated to the dendrogram having two main clusters containing the same number of elements, the points in each of them infinitesimally proximate each other. The modularity reference pole $(1,0)$ is indicated as B in Figure~\ref{fig:levelsets}. This type of dendrogram has overall hierarchy equal to zero.

\begin{figure}[ht]
  \centering
     \includegraphics[width=0.55 \textwidth]{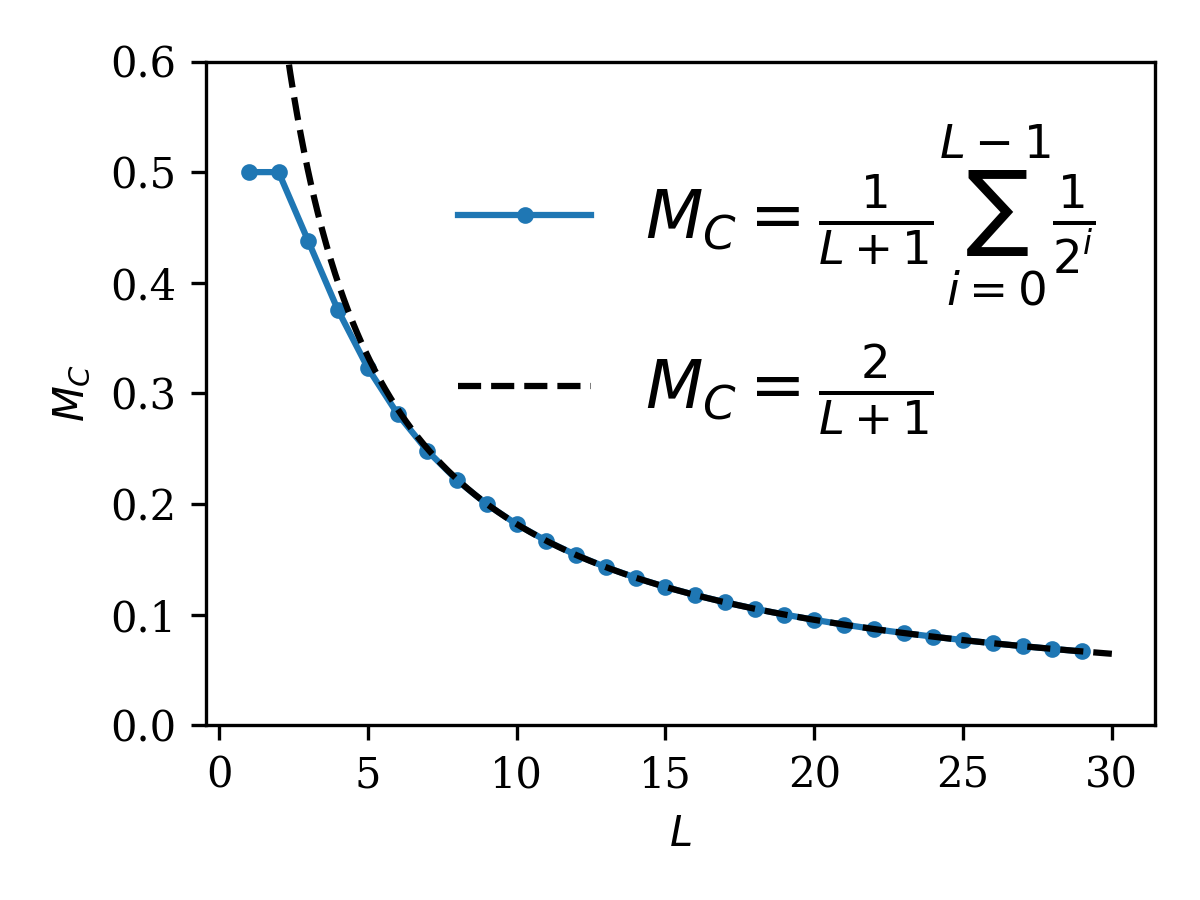}
  \caption{The coordinate $M_C$ of the third pole of simplicity in terms of the number of merging levels $L$ is presented in terms of numeric calculation (continuous curve) as well as a respective approximation (dashed curve).}
  \label{fig:Pole_C}
\end{figure}

The structures with maximum hierarchy consists of complete dendrograms with merging points equally spaced along the $s-$axis. This type of dendrogram has an overall modularity value $M_C$ that depends on the number of merging levels $L$ in the dendrogram, being generally bound in the interval $[0,0.5]$. The values of $M_C$ are shown as a function of $L$ in Figure~\ref{fig:Pole_C}. In the case of $L=1$, we have $M_C=0.5$, and when the number of merging levels approaches infinity, the respectively modularity tends to zero. The third pole of simplicity is therefore understood as the point $(M_C,1)$, being identified as C in the measurement space in Figure~\ref{fig:levelsets}.

The definition of the measurement space and the three poles of simplicity allow us to suggest an objective procedure for quantification of complexity of dendrograms.

As discussed in Section~\ref{sec:Introduction}, the complexity of graphs has been typically understood while taking statistically regular graphs as a reference. Mathematically, this could be implemented in terms of the Euclidean distance from the properties of a given network and those of the perfectly regular hypercube. When this approach is applied to the measurement space in Figure~\ref{fig:levelsets}, while considering only the pole of simplicity A, the complexity of a structure would correspond to the distance from the values of overall modularity and overall hierarchy of that structure, therefore defining level-sets corresponding to concentric sections of circles along the modularity-hierarchy space.

While the above mentioned approach would provide some approximate indication about the complexity of dendrograms, it would imply that the points B and C would be assigned a relatively high value of complexity (larger or equal to 1). However, although these structures are not similar to the dendrogram associate to point A, they are not particularly complex when approached from the minimum description length principle of gauging complexity, as both structures can be described very simply.

The above reasoning leads to the consideration of all the three poles of simplicity as references for quantifying the complexity of dendrograms, all of which having the same number of hierarchical levels $L$ as the dendrogram under study. While the first two poles are constant with $N$ and $L$, the coordinate $(M_C,1)$ of the third point (C) in the modularity-hierarchy space is as shown in Figure~\ref{fig:Pole_C}.

The level-sets were obtained considering the following relationship:
\begin{align}
    C = \min (\Delta_A, \Delta_B, \Delta_C),
\end{align}
where:
\begin{align}
&\Delta_A(M,H)=\sqrt{M^2+H^2}, \\
&\Delta_B(M,H)=\sqrt{(M-1)^2+H^2}, \\
&\Delta_C(M,H)=\sqrt{(M-M_C)^2+(H-1)^2}
\end{align}
are the distances between the coordinate $(M,H)$ to each poles of simplicity. 

Figure~\ref{fig:levelsets} illustrates level-sets obtained for $L= 1, 2, 6, 8$, while considering the distances from the three poles of simplicity.

All obtained level-sets share the property of being organized around poles of simplicity, where the overall complexity is zero. However, the geometry of the level-sets changes as $L$ increases. For $L=1$ the level sets present bilateral symmetry respectively to the vertical direction. A markedly similar complexity landscape can be observed in (b) for $L=2$. As $L$ increases, the pole C progressively shifts to the left-hand side of the plots. The positions of the poles A and B do not depend of the number of levels $L$.

\begin{figure}[ht]
  \centering
     \includegraphics[width=0.55 \textwidth]{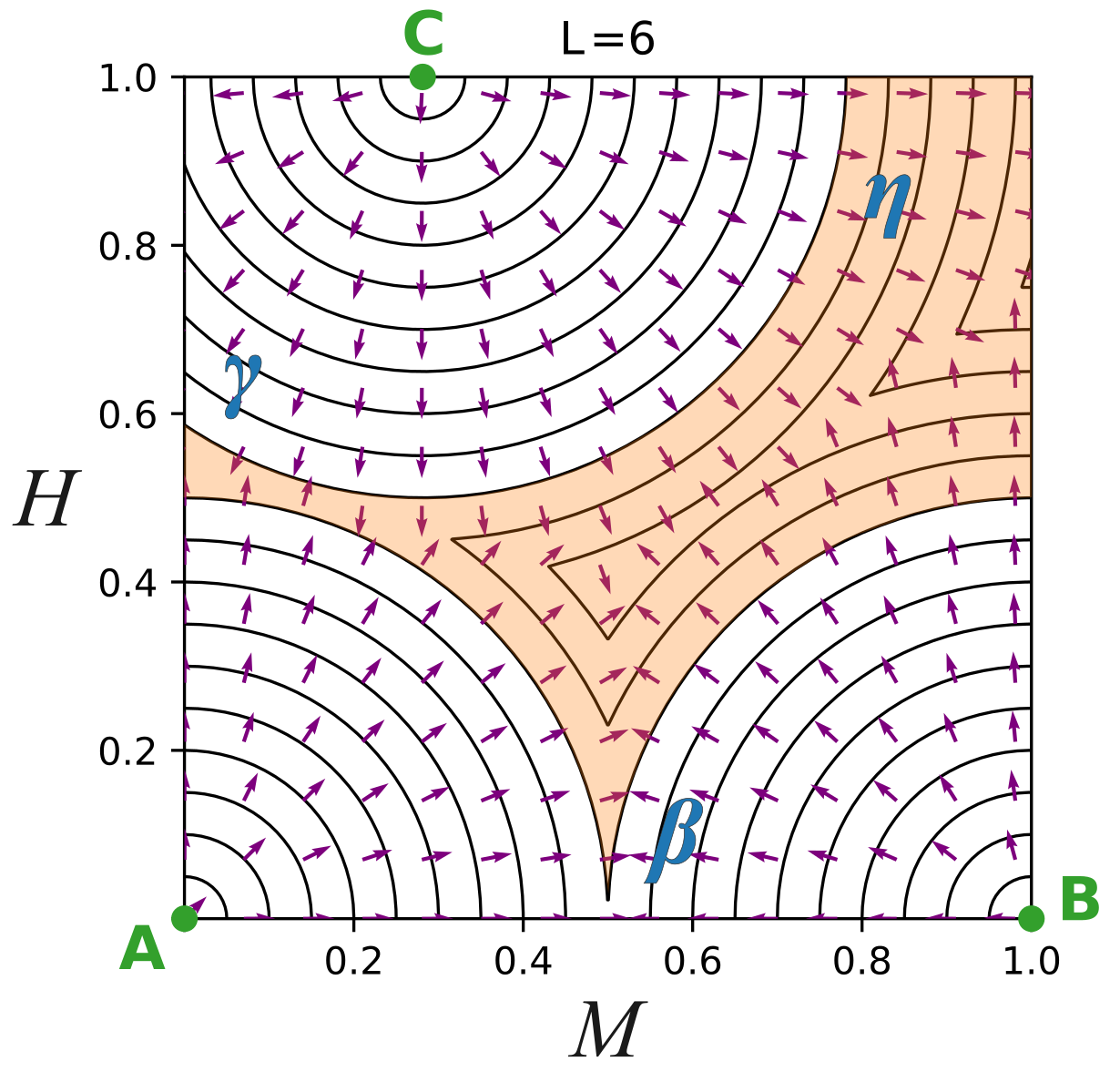}
  \caption{The gradient field of the complexity landscape for $L$ = 6, including the identification of the three regions of complexity $\beta$, $\gamma$, and $\eta$. The latter region is spatially limited because the space to its right-hand side is empty (no dendrograms can present those values of modularity and hierarchy).}
  \label{fig:grads}
\end{figure}

Figure~\ref{fig:grads} presents the gradient of the scalar fields associated to the level-sets in Figure~\ref{fig:levelsets}.

Three characteristic regions of complexity can be identified, which are henceforth identified as $\beta$, $\gamma$, and $\eta$. In addition to presenting a high value of overall complexity, dendrograms inside or near the first region, namely $\beta$, are characterized by high modularity and low hierarchy. The region $\gamma$ indicates complex dendrograms with low modularity and high hierarchy. Dendrograms inside or near region $\eta$ are complex and also characterized by high values of modularity and hierarchy.

\section{Results and Discussion}

In this section, the potential of the concepts and methods for quantifying complexity of dendrograms is illustrated respectively to synthetic dendrograms, as well as dendrograms obtained from prime partition networks, a type of fractal network, DLA structures and Collatz networks.

\subsection{Synthetic Dendrograms}

\begin{figure}[ht]
  \centering
     \includegraphics[width=0.99 \textwidth]{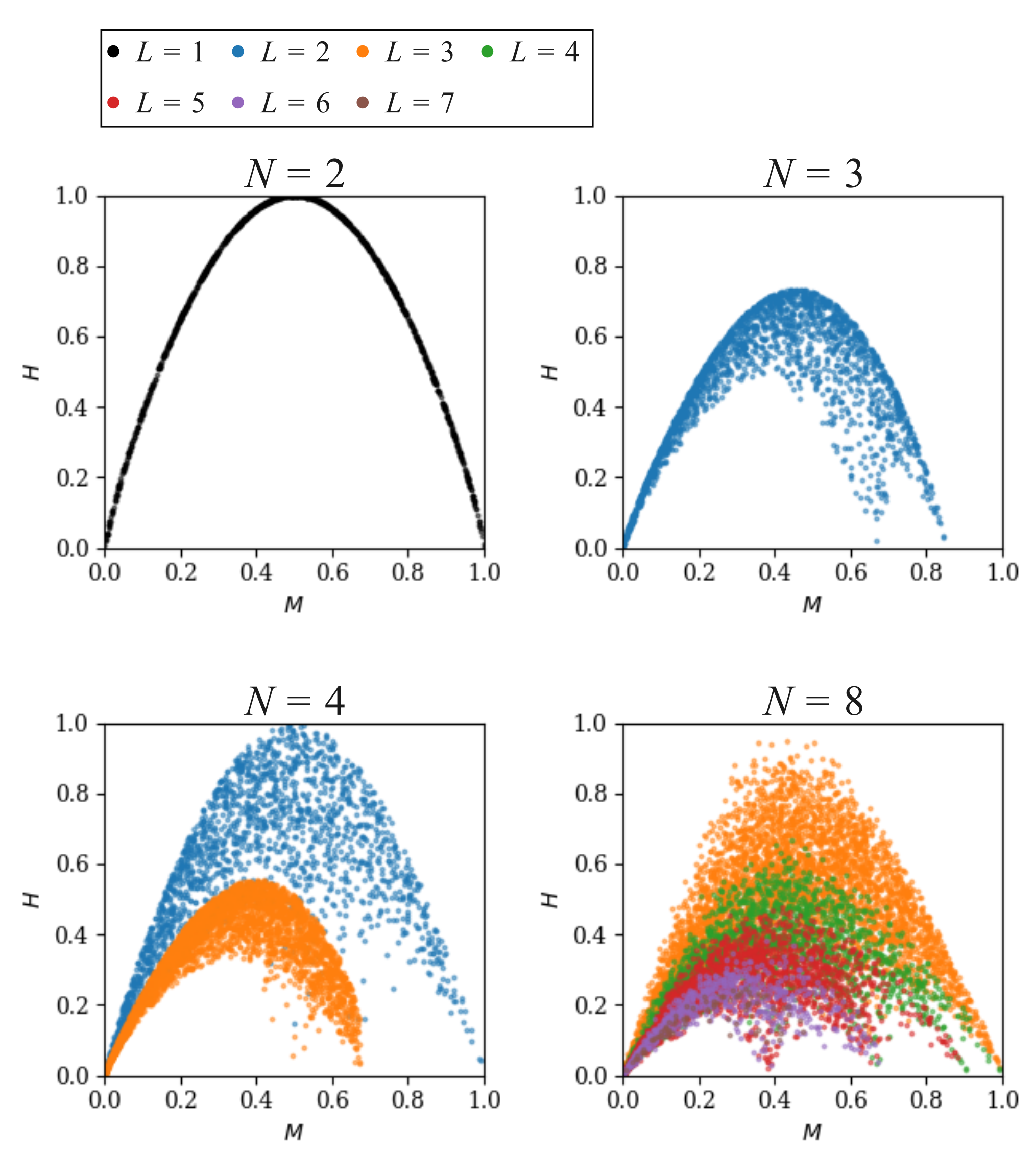}
  \caption{Distribution of values of overall modularity and overall hierarchy for several randomly synthesized dendrograms with $N=2, 3, 4, 8$ leaves. The number $L$ of hierarchical levels is shown in different colors.}
  \label{fig:den_synthetic}
\end{figure}

First, we consider the generation of synthetic dendrograms described in Section~\ref{sec:BasicConcepts} as a means of obtaining several samples of dendrograms with varying modularity and hierarchy. More specifically, we obtain several of these dendrograms for different values of $N$ in order to observe their distribution in the modularity-hierarchy space. Figure~\ref{fig:den_synthetic} presents the distribution in the $M \times H$ space of randomly generated synthetic dendrograms for $N=2, 3, 4,$ and $8$.

The results obtained for $N=2$ reveal a complete dependency between the overall modularity and overall hierarchy for this particular case. That is because, given the reduced degree of topological and metric freedom characterizing these structures, one of this measurement completely specifies the other, yielding a perfectly compact curve that resembles an inverted parabola which includes the poles of simplicity A and B. The maximum value $1.0$ of overall hierarchy is obtained for overall modularity equal to $0.5$.

Unlike the previous situation, the distribution shown for $N=3$ presents noticeable dispersion of points limited by a border whose shape resembles an inverted parabola. This dispersion stems from the fact that dendrograms with three leaves have enough degrees of freedom so that modularity and hierarchy are fully interrelated. Of particular interest is the fact that the maximum value of overall hierarchy observed is smaller than $1.0$ as a consequence of all the dendrograms in this plot being incomplete.

The distribution obtained for dendrograms with 4 leaves, which can have $L=2$ or $L=3$, is observed to include two groups, indicated in blue and orange, corresponding to these two different values of $L$. Maximum hierarchy is observed only for dendrograms with $L=2$, which are all complete. At the same time, observe that all dendrograms identified as orange points are incomplete and, therefore, cannot present maximum value of overall modularity.

Several subgroups, presenting some overlap, can be identified (different colors) in the case $N=8$, corresponding to different values of $L$. Only dendrograms with $L=3$ are complete, and therefore can eventually reach maximum value of overall hierarchy. For all other values of $L$ in this case, the dendrograms are incomplete and therefore cannot have either maximum overall modularity or overall hierarchy. In addition, the maximum value of hierarchy observed for each of these groups decreases with $L$, as the dendrograms become progressively more irregular.

\begin{figure}[ht]
  \centering
     \includegraphics[width=0.9 \textwidth]{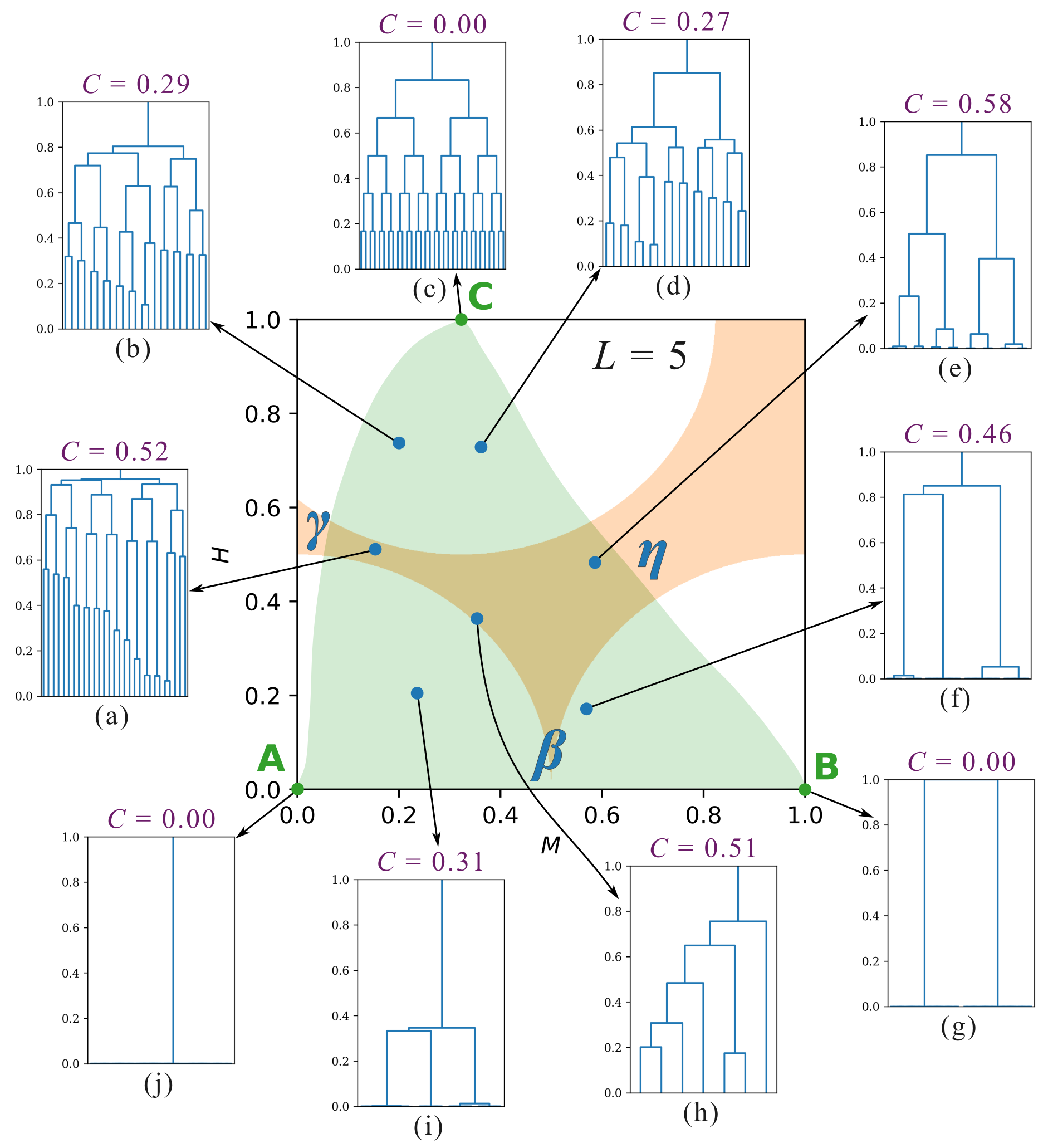}
     \caption{Illustration of several dendrograms for $L=5$ associated to respective coordinates $(M,H)$. Their overall complexity is also presented in the figure.}
  \label{fig:HxM}
\end{figure}

Figure~\ref{fig:HxM} illustrates several examples of dendrograms, each associated to a respective point $(M,H)$ in the modularity-hierarchy space for $L=5$. Their respective overall complexity values $C$, as well as the dendrograms associated to the three poles of simplicity, are also shown in the figure. The region in orange indicates high complexity values ($C > 0.5$) and the region in green corresponds to an approximation of the region where dendrograms can be found. The dendrogram (a), which resulted with one of the highest overall complexity values $C=0.52$, is associated to the region $\gamma$, therefore presenting a relatively large value of hierarchy and a relatively low value of modularity. Another example of dendrogram with high value of overall complexity is shown in (h), presenting intermediate values of both modularity and hierarchy. Dendrogram (e) presents the largest value of overall complexity ($C=0.58$), as well as relatively high values of both hierarchy and modularity.

\subsection{Case Examples}

The first case example concerning dendrograms obtained from complex networks relates to \emph{prime partition networks}~\cite{benatti2025}. In this type of network, each node corresponds to a prime number, while directed edges indicate how these values can be obtained as the sum of two prime numbers or of a prime number and twice the value of a prime number. As described in~\cite{benatti2025}, dendrograms can be obtained from these networks by considering the edge betweenness centrality between nodes and groups of nodes.

\begin{figure}[ht]
  \centering
     \includegraphics[width=0.99 \textwidth]{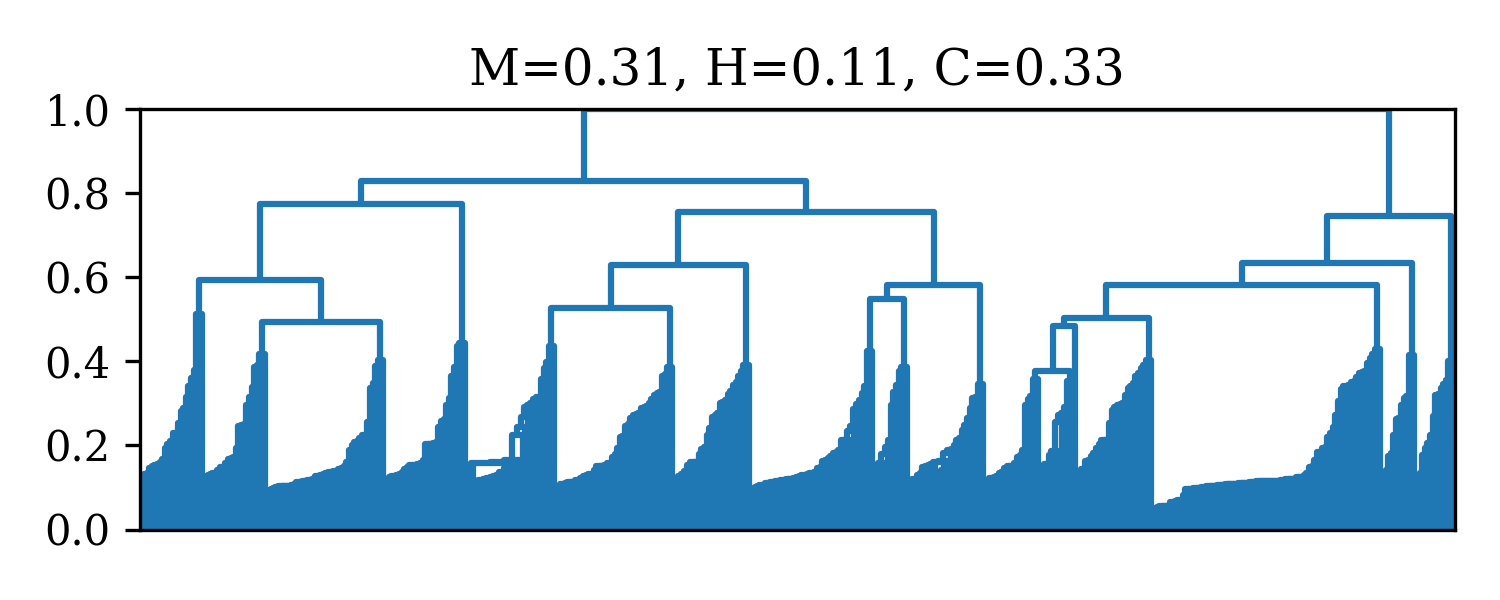}\\ \hspace{.95 cm} (a)\vspace{.8 cm}
     
     \includegraphics[width=0.6 \textwidth]{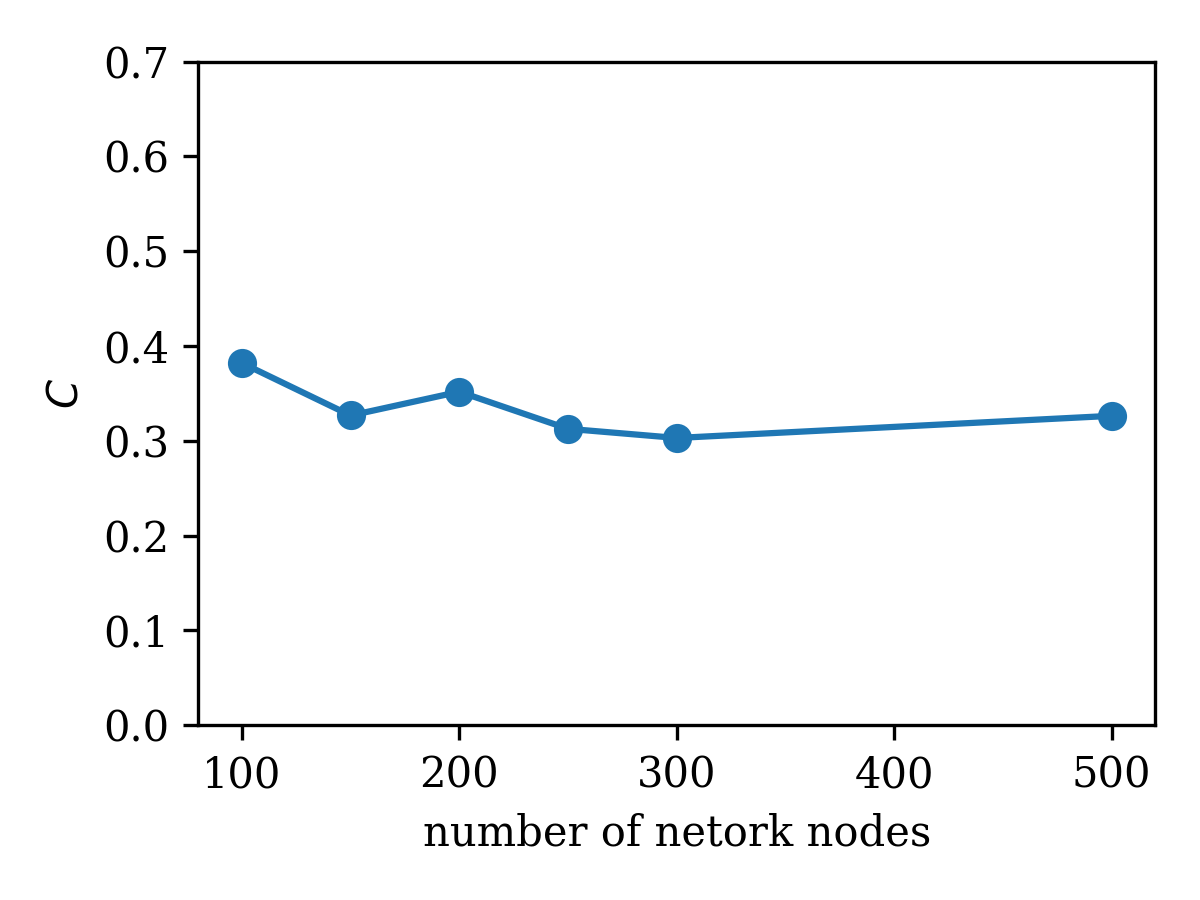}\\ \hspace{.95 cm} (b)
  \caption{Dendrogram of prime partition network for the 500 first prime numbers (a), and the values (b) of the overall complexity associated with these types of networks for some values of the number of prime network nodes.}
  \label{fig:prime_den}
\end{figure}

Figure~\ref{fig:prime_den}(a) illustrates the prime partition network obtained for the first $N=500$ prime numbers, including the values of its overall modularity, hierarchy, and complexity.

Shown in Figure~\ref{fig:prime_den}(b) are the values of overall complexity obtained for dendrograms of prime partition networks with varying the numbers of network nodes. Interestingly, the overall complexity can be observed to have resulted mostly constant, indicating that this type of networks tend to preserve, at least for the considered values of the number of nodes, their overall complexity as quantified by using the approach described in the present work.

Another type of dendrogram can be obtained from the fractal networks described in~\cite{benatti2024}. These networks are generated by replacing a same basic motif while taking one of its nodes as reference. Dendrograms have been respectively obtained by considering the edge betweenness centrality between nodes and groups of nodes.

\begin{figure}[ht]
  \centering
     \includegraphics[width=0.99 \textwidth]{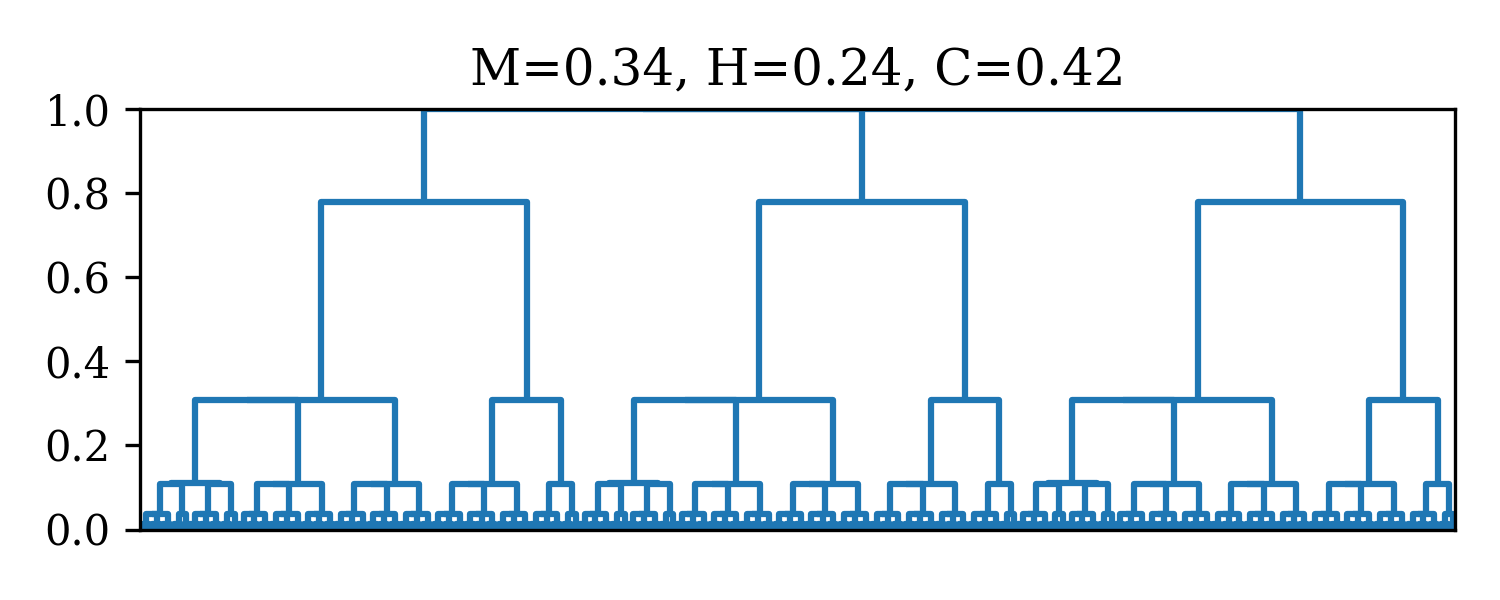}\\ \hspace{.95 cm} (a)\vspace{.8 cm} \\
     \includegraphics[width=0.6 \textwidth]{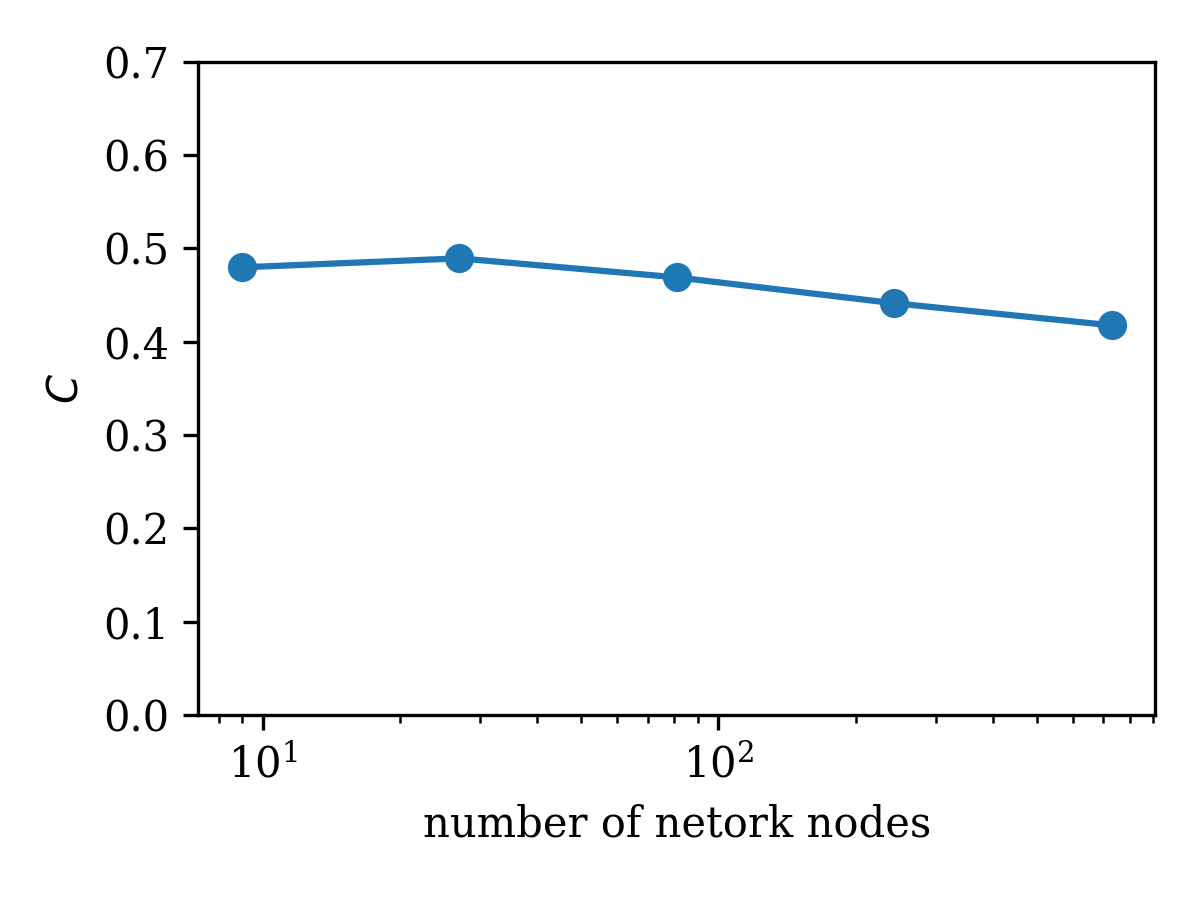}\\ \hspace{.95 cm} (b)
  \caption{Dendrogram of a fractal network (a) of the type described in~\cite{benatti2024}, and values of overall complexity for different stages of this type of structure (b).}
  \label{fig:fractal_den}
\end{figure}

Figure~\ref{fig:fractal_den}(a) presents the dendrogram of a fractal network with $N=729$ nodes. The values of overall complexity obtained for other growth stages of the same type of fractal network, shown in (b) indicate, as in the previous case involving prime partition networks, that the complexity of the dendrograms associated to this type of fractal networks also tends to remain nearly constant as $N$ is increased.

\begin{figure}[ht]
  \centering
     \includegraphics[width=0.3 \textwidth]{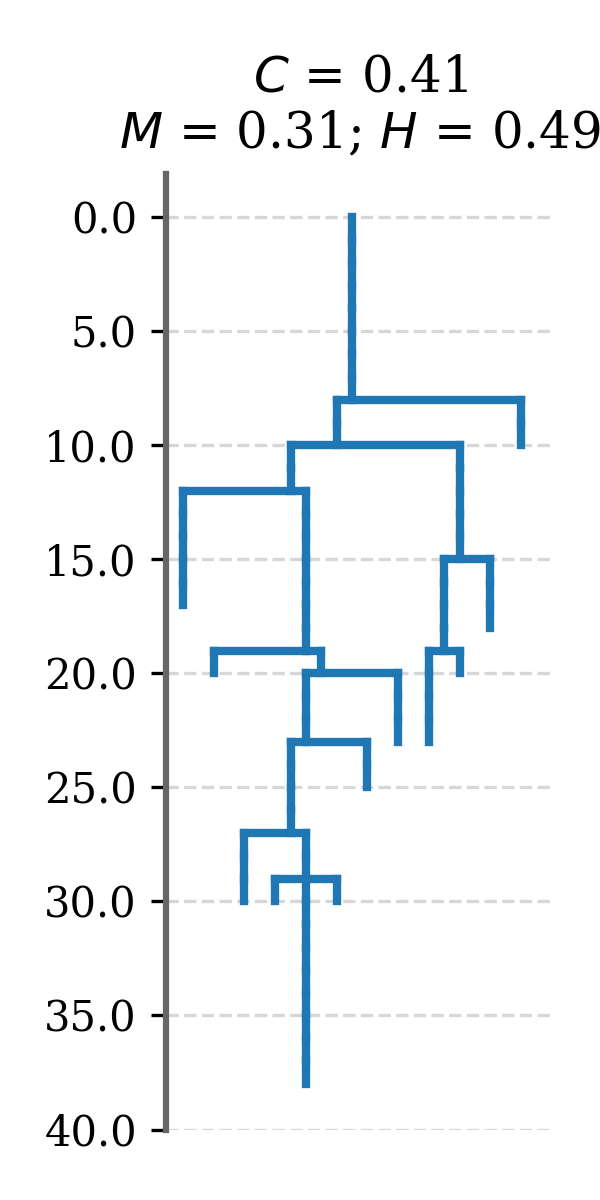}
     \includegraphics[width=0.3 \textwidth]{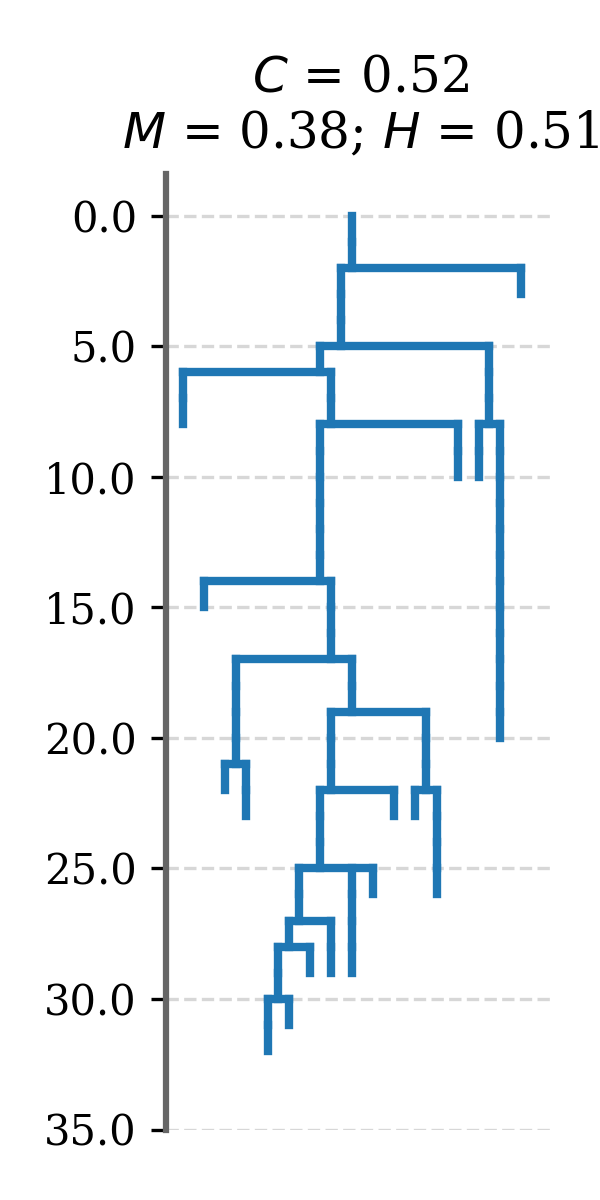}
     \includegraphics[width=0.3 \textwidth]{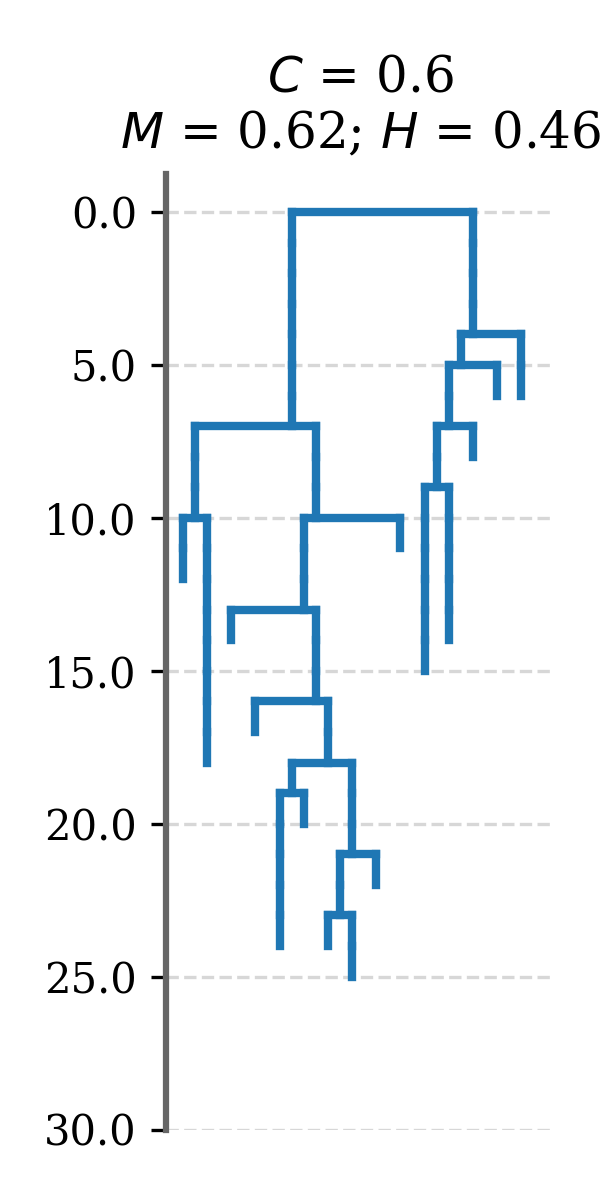}\\
     \hspace{.95 cm} (a) \hspace{3.4 cm} (b) \hspace{3.4 cm} (c)
  \caption{Three examples of DLA dendrograms and their respective values of overall modularity, hierarchy, and complexity.}
  \label{fig:DLA_ex}
\end{figure}

We now consider additive dendrograms obtained from diffusion-limited aggregation (DLA, e.g.~\cite{witten1981}). Figure~\ref{fig:DLA_ex} presents three dendrograms of this type, indicating the respective values of overall modularity, hierarchy and complexity. The most complex among the three dendrograms in the figure is characterized by relative high value of overall modularity (in particular, observe the relatively long branch of two groups) and moderate value of overall hierarchy (the merging levels are not evenly separated).

\begin{figure}[ht]
  \centering 
  \includegraphics[width=0.99 \textwidth]{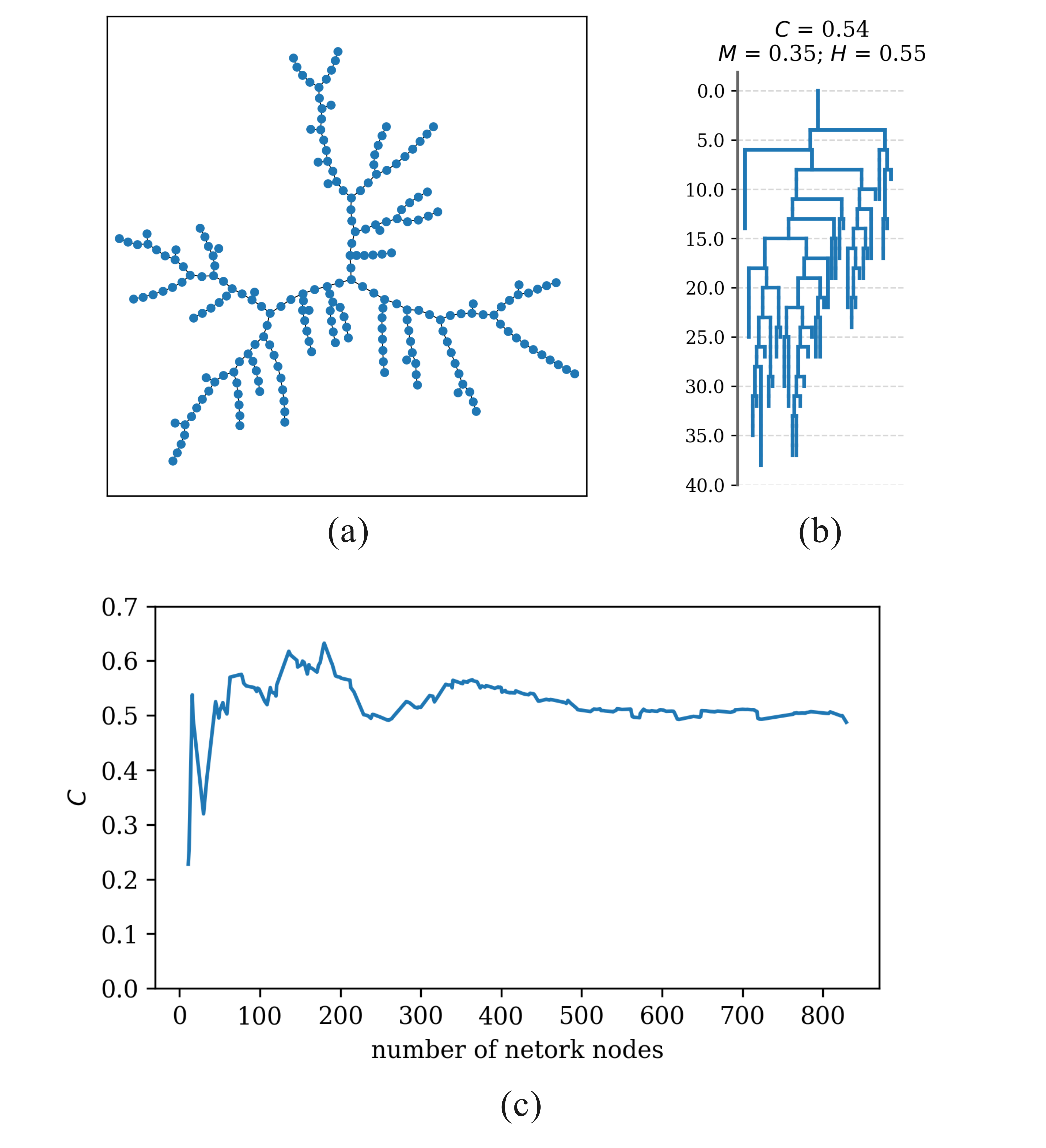}
  \caption{A Collatz network with 217 nodes (a) visualized by using the Kamada-Kawai methodology (e.g.~\cite{kamada1989}), its respective additive dendrogram (b), and the overall complexity of several Collatz networks in terms of their size (c).}\label{fig:collatz}
\end{figure}

As an additional illustration of the quantification of the overall complexity of dendrograms, Collatz networks (e.g.~\cite{canavesi2021}) have been considered. Figure~\ref{fig:collatz}(a) exemplifies a Collatz network for 217 nodes, and its respective dendrogram (b). The overall complexity values estimated for several Collatz networks with an increasing number of nodes are shown in Figure~\ref{fig:collatz}(c). 

As observed for the prime partition networks and the adopted fractal networks, the overall complexity of the Collatz dendrograms tended to a nearly constant value of $\approx 0.52$. Interestingly, the Collatz dendrogram presented the highest overall complexity among these three types of dendrograms, which is in agreement with a visual comparison of the sample dendrograms in Figures~\ref{fig:prime_den}(b),~\ref{fig:fractal_den}(a), and~\ref{fig:collatz}(a).

\section{Concluding Remarks}

Modularity, hierarchy, and complexity are particularly important properties of graphs, networks, and dendrograms. Based on recent developments on modularity~\cite{benatti2026} and hierarchy˜\cite{benatti2026hier}, the present work developed an approach to quantifying the complexity of dendrograms in the two-dimensional space defined by their overall modularity and overall hierarchy, as well as on the definition of three poles of simplicity.

When mapped into the modularity-hierarchy space, the approach typically adopted for distinguishing complex networks from graphs, namely how distant (different) a given network is from a uniformly random counterpart, was argued to be insufficient as it would assign substantial values of complexity to the very simple dendrograms correspond to those with maximum modularity and hierarchy.

In order to complement the characterization of complexity, two additional references for simplicity, namely the points in the modularity-hierarchy space corresponding to the dendrograms with maximum modularity and hierarchy, were incorporated into the approach, therefore totaling 3 poles of simplicity A, B, and C.

The resulting methodology for quantifying the complexity of dendrograms there consists of: given a dendrogram with $L$ levels, its minimal distance to the three poles of simplicity with the same number of levels is estimated and taken as the resulting complexity $C$.

It is interesting to observe that, in the described approach, modularity and hierarchy are taken as the two mostly uncorrelated measurements (features) used to describe the dendrograms, while the complexity is understood as a measurement derived from those two features while adopting specific poles of simplicity. The resulting methodology therefore combines the method considering the distance to references of simplicity and the minimum description approach.

The surface of complexity values (a scalar field) defined in terms of the modularity and hierarchy was studied in terms of respective level-sets, revealing three foci corresponding to the three poles of simplicity, where complexity is zero. Therefore, the dendrograms with maximum overall modularity and overall hierarchy become associated to null complexity value, which is compatible with their nearly minimal description length.

In addition, three regions of high complexity have been identified and labeled as $\beta$ (modularity higher than hierarchy), $\gamma$ (hierarchy larger than modularity), and $\eta$ (relatively high values of both modularity and hierarchy). These regions provide a principled way to identify three respective types of dendrogram complexity.

The distributions of the overall modularity and overall hierarchy of dendrograms were studied by considering a methodology for synthesizing a virtually unlimited number of generic dendrograms with specified values of $N$ and $L$. The described concepts and methods have also been illustrated to ultrametric and additive dendrograms obtained from fractal, prime partition, DLA, and Collatz networks.

Although the present approach considered the three described poles of simplicity, the number and type of these poles of reference can be eventually modified in order to address specific situation and research questions.

Because graphs and complex networks can be transformed into respective dendrograms~\cite{benatti2026net}, the concepts and methods described in the present work can be directly applied to the quantification and classification of the level and type of complexity of those structures. Since graphs can represent virtually any type of interconnected discrete system and dynamics, the described approach can also be used to quantify the complexity of those structures and systems. These prospects lead to interesting further developments, with potential to obtaining more comprehensive quantification, classification, and understanding of the complexity of interconnected structures.

\section*{Acknowledgments}
A. Benatti is grateful to FAPESP (grant 2025/26083-7 and 2022/15304-4). Luciano da F. Costa thanks CNPq (grant no.~313505/2023-3) and FAPESP (grant 2022/15304-4).

\bibliography{ref}
\bibliographystyle{unsrt}

\end{document}